\documentclass[
    aps,
    prl,
    reprint,
    superscriptaddress
]{revtex4-2}

\usepackage{graphicx}
\usepackage{longtable}
\usepackage{bm}
\usepackage{dcolumn}
\usepackage{amssymb}
\usepackage{amsmath}
\usepackage{multirow}
\usepackage{parskip}
\usepackage{array,multirow}
\usepackage{multirow}
\usepackage{dcolumn}
\usepackage{afterpage}
\usepackage{rotating}
\usepackage{hyperref}
\usepackage{xcolor}
\usepackage{titlesec}
\usepackage{float}
\usepackage{ifxetex,ifluatex}
\usepackage{xcolor}
\usepackage[english]{babel}
\usepackage[sort&compress]{natbib}
\usepackage{bibunits}
\usepackage{xfrac}
\usepackage{graphicx}
\usepackage{threeparttable}
\usepackage{mathpazo}
\usepackage{textcomp}
\usepackage{nicefrac} 
\usepackage[perpage]{footmisc} 

\begin{document}

\title{Crystal Handedness Controls Spin Textures and Nonlinear Hall Responses in C40 HfSn$_2$}

\author{Jorge Cardenas-Gamboa}
\thanks{jicg1@ifw-dresden.de}
\affiliation{Leibniz Institute for Solid State and Materials Research Dresden, 01069 Dresden, Germany}

\author{I\~nigo Robredo-Magro}
\affiliation{Luxembourg Institute of Science and Technology (LIST), L-4362 Esch/Alzette, Luxembourg}

\author{Jonathan Alaria}
\affiliation{Department of Physics, University of Liverpool, Oxford Street, Liverpool L69 7ZE, United Kingdom}
\affiliation{Laboratoire CRISMAT, Universit\'e de Caen Normandie, ENSICAEN, CNRS UMR 6508, Normandie Univ., Caen, France}
\affiliation{School of Physics, University College Cork, Cork T12 YN60, Ireland}

\author{Matthew J. Rosseinsky}
\affiliation{Materials Innovation Factory, Department of Chemistry, University of Liverpool, Liverpool, United Kingdom}

\author{Claudia Felser}
\affiliation{Max Planck Institute for Chemical Physics of Solids, 01187 Dresden, Germany}

\author{Jeroen van den Brink}
\affiliation{Leibniz Institute for Solid State and Materials Research Dresden, 01069 Dresden, Germany}
\affiliation{W\"urzburg-Dresden Cluster of Excellence ctd.qmat, Technische Universit\"at Dresden, 01062 Dresden, Germany}

\author{Maia G. Vergniory}
\thanks{maia.vergniory@usherbrooke.ca}
\affiliation{Donostia International Physics Center, 20018 Donostia-San Sebasti\'an, Spain}
\affiliation{D\'epartement de Physique et Institut Quantique, Universit\'e de Sherbrooke, Sherbrooke, QC J1K 2R1, Canada}
\affiliation{Regroupement Qu\'eb\'ecois sur les Mat\'eriaux de Pointe (RQMP), Montr\'eal, QC H3T 3J7, Canada}

\date{\today}

\begin{abstract}
Structural chirality provides a route to controlling electronic spin textures and transport responses, although different physical responses can exhibit distinct dependencies on crystal handedness. Here, we investigate the hexagonal C40 family of TMX$_2$ compounds, focusing on HfSn$_2$ as an experimentally realized representative. Using first-principles calculations, we identify a predominantly radial in-plane spin texture on its quasi-two-dimensional Fermi surface, a sizable intrinsic spin Hall conductivity, and a finite Berry curvature dipole. The dominant spin Hall conductivity component reaches 485 $(\hbar/e)(\Omega\,\mathrm{cm})^{-1}$ at the Fermi level and approximately 750 $(\hbar/e)(\Omega\,\mathrm{cm})^{-1}$ at 0.3 eV above it. Reversing the structural handedness reverses both the spin polarization and the Berry curvature dipole, while leaving the symmetry-allowed spin Hall conductivity components unchanged. We further show that crystal symmetry constrains the Berry curvature dipole contribution to the nonlinear Hall response, which requires electric-field components both parallel and perpendicular to the basal plane. Comparisons with TaSi$_2$ and MoSi$_2$ illustrate how chemical composition and electronic filling influence the magnitude of these responses. Our results establish HfSn$_2$ as a platform for investigating the contrasting effects of structural chirality on spin and nonlinear charge transport.
\end{abstract}

\maketitle
\vspace{-10pt}
\section{Introduction}
\vspace{-10pt}


Structural chirality, arising from the absence of improper symmetry operations (inversion, mirror, and rotoinversion), has emerged as a powerful route for realizing unconventional electronic, optical, and transport phenomena in crystalline solids~\cite{intr_fecher2022chirality,intr_flack2003chiral}. Chiral crystal structures may occur either as enantiomorphs within the same space group or as enantiomorphic pairs belonging to symmetry-related space groups of opposite handedness~\cite{intr_king2003chirality}. In both cases, responses that are odd under mirror reflection reverse sign between opposite enantiomers, providing physical signatures of structural handedness, whereas even responses remain unchanged~\cite{intr_bousquet2025structural}. Chirality-related phenomena include circular dichroism~\cite{intr_jahnigen2023vibrational}, chiral phonon transport~\cite{intr_juraschek2025chiral}, and spin-selective effects~\cite{intr_naaman2012chiral,intr_evers2022theory}, with important implications for optoelectronic~\cite{intr_cardenas2025photostriction,intr_martin,intr_zeng2025photo} and spintronic applications~\cite{intr_yang2021chiral,intr_mengli,flicker_intr,f_juan}.

\begin{figure*}[t]
    \centering    
    \includegraphics[width=\linewidth]{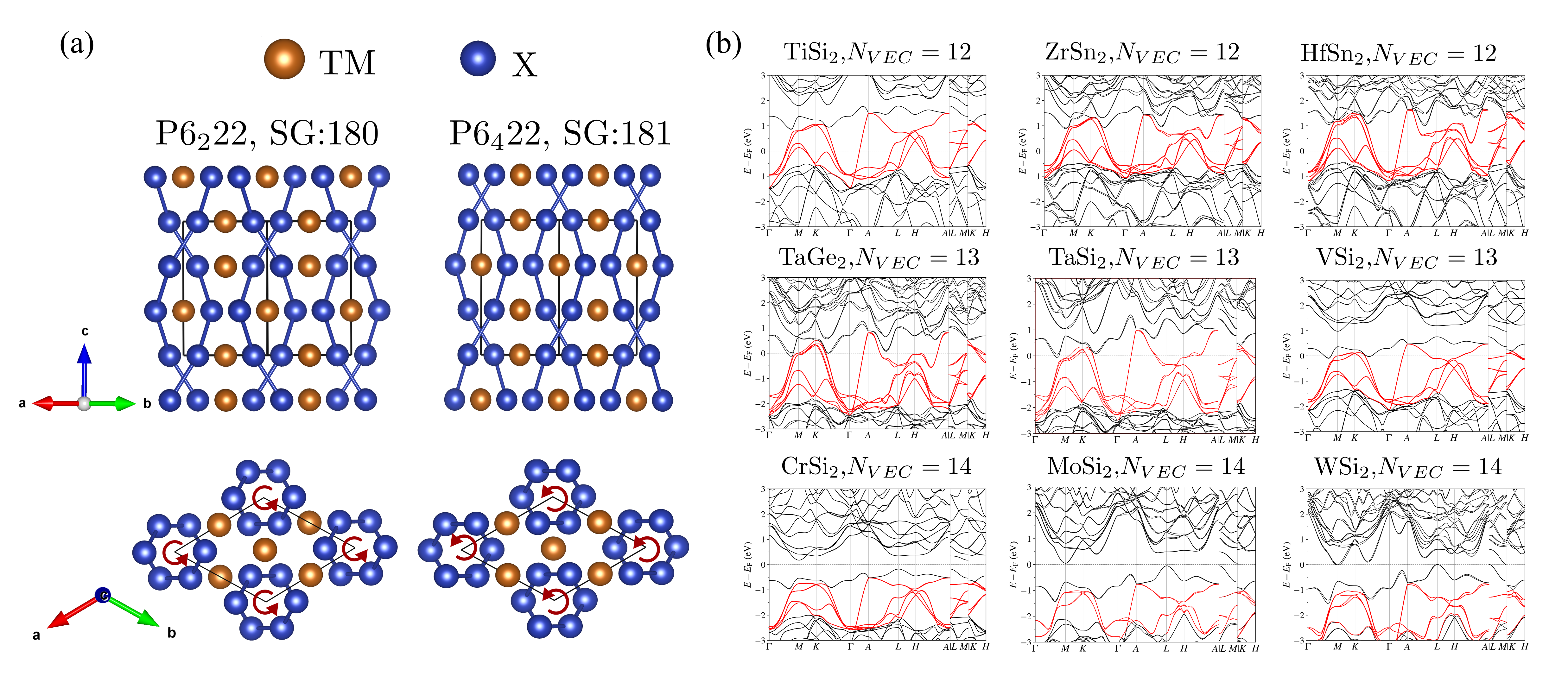}
    \caption{\textbf{Crystal structure and electronic bands of C40 compounds.} (a) Side and top views of the TM$X_2$ structure in the enantiomorphic space groups $P6_222$ (No.~180) and $P6_422$ (No.~181). Orange and blue spheres represent TM and $X$ atoms, respectively. Red arrows indicate handedness associated with its structure. (b) Calculated band structures (with SOC) in the C40 structure, grouped by valence-electron count per formula unit: 12 electrons for TiSi$_2$, ZrSn$_2$, and HfSn$_2$ (top row), 13 electrons for TaGe$_2$, TaSi$_2$, and VSi$_2$ (middle row), and 14 electrons for CrSi$_2$, MoSi$_2$, and WSi$_2$ (bottom row). Energies are referenced to the Fermi level of each compound. Bands highlighted in red indicate corresponding band features across the series.  The comparison includes C40 structural models independently of whether C40 is the equilibrium phase of the corresponding composition.}
    \label{Figc40}
\end{figure*}


In metals, spin-orbit coupling (SOC) links the crystal handedness to the electronic spin, producing momentum-space spin textures that are constrained by symmetry and which reverse with handedness. Experimental and theoretical studies have reported chirality-dependent spin textures and current-induced spin polarization, linking crystal handedness to spin-momentum locking and charge-to-spin conversion~\cite{Te_spin_enantio,Shiota2021,Roy2022}. Transport responses can be classified in the same way. Nonlinear Hall effects governed by the Berry curvature dipole are handedness-odd and change sign between enantiomers~\cite{Sodemann2015,BCD_joseph2024chirality}. The intrinsic spin Hall conductivity, in contrast, may be handedness-even or handedness-odd depending on the space group and on the tensor component considered~\cite{SHE_sinova,Xiong2026_probing_chirality}. A single chiral metal can therefore host both kinds of response, so that reversing its structural handedness may switch some of them while leaving others intact~\cite{tokura2018nonreciprocal}. Chiral materials with a sizable spin Hall conductivity and a finite Berry curvature dipole are thus natural platforms for establishing which responses handedness controls and which it does not.

Doing so cleanly requires access to both enantiomers of the same compound. Intermetallic compounds crystallizing in the C40 structure provide such a setting. In C40 compounds, the two enantiomers are distinguished by the $6_2$ and $6_4$ screw axes along the $c$ axis, which have opposite helical sense, and belong to the enantiomorphic space groups $P6_222$ (No.~180) and $P6_422$ (No.~181)~\cite{sakamoto2005enantiomorph,c40_fam}. Handedness is thus encoded directly in the space-group label, which allows spin textures and transport responses to be compared upon reversal of structural handedness. This distinguishes C40 from other well-studied chiral families such as B20 compounds like PdGa and PtGa~\cite{pdga_1,ptga_1,b20,robredo2024multifold,OAM}, where opposite enantiomers belong to the same space group. In addition, the C40 family spans a range of compositions within a common chiral structural framework, so that its electronic structure can be compared across compounds that differ in electronic filling~\cite{intr_fecher2022chirality,intr_bousquet2025structural}.

 We choose HfSn$_2$ as a representative member of the C40 family because its chiral crystal structure and quasi-two-dimensional electronic transport have recently been investigated experimentally~\cite{hfsn2_lin2026decoupling}. However, the influence of structural handedness on its spin textures and transport responses remains largely unexplored.~Using first-principles calculations, we compare its two enantiomeric structures through their momentum-dependent Fermi-surface spin textures, intrinsic spin Hall conductivity, and Berry curvature dipole, in order to establish which of these responses reverse with structural handedness and which do not. We further examine representative C40 compounds with different electron counts to investigate the influence of electronic filling on these responses. While their magnitudes depend on the details of the electronic structure, the symmetry-governed relationships between opposite enantiomers are expected to extend across the nonmagnetic C40 family.

\begin{figure*}[t]
    \centering
    \includegraphics[width=\linewidth]{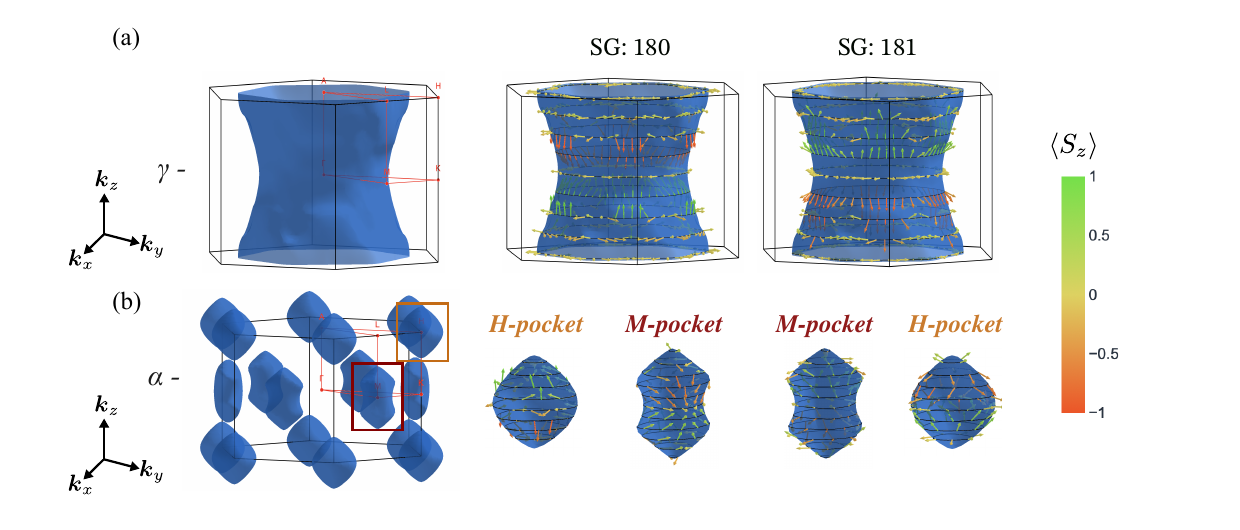}
    \caption{\textbf{Enantiomer-dependent Fermi-surface spin texture of HfSn$_2$.}
    (a) Quasi-two-dimensional $\gamma$ sheet and its spin texture on selected constant-$k_z$ contours for the $P6_2 22$ (SG~180) and $P6_4 22$ (SG~181) enantiomers.
    (b) Three-dimensional $\alpha$ sheet with representative H- and M-centered pockets highlighted (orange and red solid lines) and their corresponding spin textures enlarged for both enantiomers. Arrows indicate the spin orientation, while their color represents the out-of-plane component $\langle s_z\rangle$. Additional contour lines serve as visual guides to follow the spin texture across the Fermi surface.}
    \label{Fig2}
\end{figure*}

\section{C40 structure and HfSn$_2$: Electronic structure and spin texture}

The C40 structure adopted by intermetallic compounds of general composition TM$X_2$ is commonly associated with the CrSi$_2$ prototype, occurring in the enantiomorphic space groups $P6_222$ (No.~180) and $P6_422$ (No.~181)~\cite{tanaka2001refinement,sakamoto2005enantiomorph}. Here, TM denotes a transition metal and $X=$ Si, Ge, or Sn. The two enantiomorphic structures are distinguished by the opposite handedness of the screw operations along the hexagonal $c$ axis. Within each layer, the $X$ atoms form hexagonal motifs around the transition-metal sites, while successive layers are related through the screw symmetry, giving rise to the chiral stacking illustrated in Fig.~\ref{Figc40}(a).

The chemical flexibility of the C40 framework accommodates compounds with different electronic fillings while retaining the same underlying crystal structure. For the present comparison, we group representative TM$X_2$ compounds according to their valence-electron count ($N_{\mathrm{VEC}}$), yielding 12-, 13-, and 14-electron systems per formula unit. This count includes the outer $s$ and $d$ electrons of the transition metal and the outer $s$ and $p$ electrons of the two $X$ atoms, excluding filled inner shells. Figure~\ref{Figc40}(b) shows the band structures of representative compounds from these three groups. These examples span $3d$, $4d$, and $5d$ transition metals and different $X$ elements, providing an illustrative comparison of band features across chemical compositions and electronic fillings within the C40 framework. The corresponding optimized structural parameters are provided in the Supplemental Material Table~\ref{table:parametersc40}. The compounds exhibit similar band features, highlighted in red, whose position relative to the Fermi level varies with electron count. This correspondence suggests that chemical substitution may bring related electronic states closer to the Fermi level, while also modifying their dispersions and spin-orbit splittings. Among the 12-electron compounds considered here, HfSn$_2$ is particularly relevant because it is the only one experimentally reported to adopt the C40 structure as its ground-state phase~\cite{hfsn2_boller1960kristallstruktur,hfsn2_lin2026decoupling}. An analysis of the electronic structure of HfSn$_2$, including its density of states, band structure, and Fermi surface, is provided in the Supplemental Material Fig.~\ref{supp:dos-bands-fs}.


To determine how structural handedness affects the spin character of these Fermi-surface states, we compare the momentum-resolved spin textures of the $P6_2 22$ and $P6_4 22$ enantiomers of HfSn$_2$.~The two structures are related by reflection across the basal plane, $M_{xy}:(x,y,z)\rightarrow(x,y,-z)$, and are compared in the same Cartesian frame. Such a comparison is relevant to spin-dependent transport, as radial spin-momentum locking has been connected to current-induced spin accumulation, while chirality-dependent spin polarization has been observed experimentally in the related C40 compounds NbSi$_2$ and TaSi$_2$~\cite{Roy2022,Tenzin2023,Shiota2021}.

Figure~\ref{Fig2}(a) shows the quasi-two-dimensional $\gamma$ sheet, which extends along the $\Gamma$-A direction and exhibits a predominantly radial in-plane spin texture. All three spin components reverse between enantiomers at the same momentum. Within each enantiomer, the out-of-plane component $\langle s_z\rangle$ is finite away from the $k_z=0$ and $k_z=\pi/c$ planes, vanishes on these planes, and is odd under $k_z\rightarrow-k_z$ at fixed $(k_x,k_y)$. The spin reversal between enantiomers follows from the mirror mapping $M_{xy}$ combined with time-reversal symmetry and the twofold rotation about the $c$ axis. Both $M_{xy}$ and $C_{2z}\mathcal{T}$ map $(k_x,k_y,k_z)$ to $(k_x,k_y,-k_z)$, but transform spin as $(-s_x,-s_y,s_z)$ and $(s_x,s_y,-s_z)$, respectively. Their combination therefore yields $\langle\mathbf{s}\rangle_{P6_222}(\mathbf{k})=-\langle\mathbf{s}\rangle_{P6_422}(\mathbf{k})$ for corresponding nondegenerate states.~Additional constant-$k_z$ cuts are provided in the Supplemental Material~\ref{supp_spin_texture}.

The three-dimensional $\alpha$ sheet further illustrates how local symmetry constrains the spin texture. Figure~\ref{Fig2}(b) highlights representative pockets around the H and M points. The H-centered pocket, associated with the $D_3$ little group, exhibits a predominantly radial spin arrangement, whereas the M-centered pocket, with $D_2$ symmetry, shows stronger deviations from radial alignment. The latter is consistent with $D_2$ symmetry, which allows both Weyl- and Dresselhaus-type contributions~\cite{MeraAcosta2021,Roy2022,GosalbezMartinez2023}. Both pocket types preserve their geometry and characteristic spin-texture patterns between enantiomers, while their spin polarization reverses at the same momentum.

\section{Spin and nonlinear transport responses}

To examine how the handedness-dependent spin texture is accompanied by changes in transport, we compare the intrinsic spin Hall conductivity (SHC) and Berry curvature dipole (BCD) of the two HfSn$_2$ enantiomers. We additionally consider TaSi$_2$ and MoSi$_2$ as representative C40 compounds with $N_{\mathrm{VEC}}=13$ and 14, respectively, alongside HfSn$_2$ with $N_{\mathrm{VEC}}=12$, to investigate how these responses vary with chemical composition and electronic filling. All three compounds share the crystallographic point group $622$ and therefore obey the same symmetry constraints on their transport tensors. The SHC and BCD were calculated from Wannier-interpolated electronic structures using the formalism described in the Computational Methods. The discussion below focuses on the enantiomer comparison in HfSn$_2$, while the corresponding results for TaSi$_2$ and MoSi$_2$ are provided in the Supplemental Material~\ref{supp2}.

The SHC tensor relates the spin current to an applied electric field through $J^{\gamma}_{\alpha}=\sigma^{\gamma}_{\alpha\beta}E_{\beta}$, where $\alpha$, $\beta$, and $\gamma$ denote the spin-current direction, electric-field direction, and spin polarization, respectively. For point group $622$, symmetry restricts the SHC tensor to three independent components, related by

\begin{equation}
    \sigma^{z}_{xy}=-\sigma^{z}_{yx}, \qquad
    \sigma^{x}_{yz}=-\sigma^{y}_{xz}, \qquad
    \sigma^{x}_{zy}=-\sigma^{y}_{zx},
\end{equation}

while all remaining components vanish.~These constraints apply equally to the three C40 compounds considered here, providing a common symmetry framework for comparing their intrinsic spin Hall responses. 

\begin{figure}[t]
    \centering
    \includegraphics[width=\linewidth]{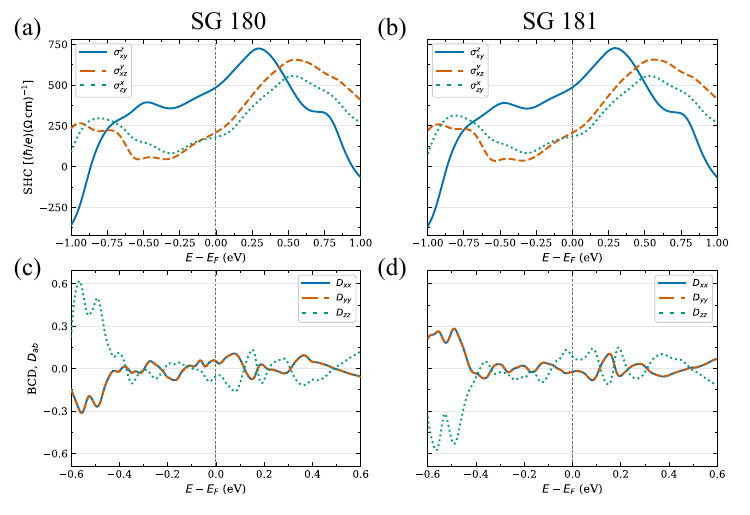}
    \caption{\textbf{Spin Hall conductivity and Berry curvature dipole of HfSn$_2$ enantiomers.} Chemical-potential dependence of the three independent symmetry-allowed SHC components for (a) $P6_2 22$ (SG~180) and (b) $P6_4 22$ (SG~181). Panels (c) and (d) show the diagonal BCD components for the respective enantiomers. The SHC remains unchanged between enantiomers, whereas the BCD reverses sign.}
    \label{Figure3}
\end{figure}

Figures~\ref{Figure3}(a,b) show the chemical-potential dependence of the independent SHC components for the two HfSn$_2$ enantiomers. Despite the reversal of their spin textures, all three components remain unchanged. This invariance follows from their transformation under the mirror mapping $M_{xy}$. The velocity components transform as $(v_x,v_y,v_z)\rightarrow(v_x,v_y,-v_z)$, whereas the spin components transform as $(s_x,s_y,s_z)\rightarrow(-s_x,-s_y,s_z)$. In the Kubo expression, the signs associated with the spin operator and the two velocity operators therefore compensate for each symmetry-allowed component. This behavior is consistent with the component-dependent transformation discussed for trigonal Se and Te, where $\sigma^{y}_{yx}$ reverses sign between mirror-related enantiomers~\cite{Xiong2026_probing_chirality}. That component is forbidden by the $622$ symmetry of HfSn$_2$.

The calculated SHC of HfSn$_2$ is comparable in magnitude to values reported in high-throughput first-principles studies of nonmagnetic materials~\cite{SHC_zhang2021different} and for chiral compounds discussed in Ref.~\cite{SHC2_dehghan2025enhancing}. The dominant SHC component, $\sigma^{z}_{xy}$, varies strongly with chemical potential, increasing from $485~(\hbar/e)(\Omega\,\mathrm{cm})^{-1}$ at $E_F$ to approximately $750~(\hbar/e)(\Omega\,\mathrm{cm})^{-1}$ near $E-E_F=0.3$~eV. The band-resolved spin Berry curvature along the selected k-path, shown in the Supplemental Material~\ref{supp_shc_band}, exhibits enhanced $\Omega^{z}_{xy}$ in the energy range where $\sigma^{z}_{xy}$ increases.

Comparison with TaSi$_2$ and MoSi$_2$ shows that HfSn$_2$ exhibits a substantially larger intrinsic SHC at the respective Fermi levels, despite all three compounds sharing the same symmetry-allowed tensor form (Supplemental Fig.~\ref{supp2}). Sensitivity to electronic occupation has also been reported experimentally in TaSi$_2$, where the effective damping-like spin-orbit torque efficiency and the inferred intrinsic SHC increase at elevated temperature~\cite{ishida2023enhanced}. This enhancement was attributed to thermally activated contributions from states near band degeneracies close to the Fermi level, providing a complementary illustration of how nearby electronic states influence the C40 spin Hall response.


We next examine the Berry curvature dipole (BCD), which characterizes the dipolar distribution of Berry curvature in momentum space and can generate a nonlinear Hall response in systems lacking inversion symmetry, even when time-reversal symmetry is preserved~\cite{Sodemann2015,YangSkinner2026}. The associated second-order charge current is expressed as $j_{\alpha}^{(2)}=\chi_{\alpha\beta\gamma}E_{\beta}E_{\gamma}$, where $\chi_{\alpha\beta\gamma}$ denotes the BCD contribution to the nonlinear conductivity tensor. In the dc limit and within the semiclassical constant-relaxation-time approximation, the BCD contribution satisfies $\chi_{\alpha\beta\gamma}\propto\epsilon_{\alpha\gamma\delta}D_{\beta\delta}$, where $\epsilon_{\alpha\gamma\delta}$ is the Levi-Civita symbol and repeated Cartesian indices are summed. The proportionality factor depends on the relaxation time. For point group $D_6$ ($622$), symmetry requires $D_{xx}=D_{yy}$ and vanishing off-diagonal components, yielding

\begin{equation}\label{BCD}
    D =
    \begin{bmatrix}
    D_{xx} & 0 & 0 \\
    0 & D_{xx} & 0 \\
    0 & 0 & D_{zz}
    \end{bmatrix}.
\end{equation}

For this tensor form, the semiclassical BCD mechanism produces a dc nonlinear Hall current proportional to $D_{zz}-D_{xx}$. Taking $z\parallel c$, the current lies in the basal plane, perpendicular to the in-plane electric-field component, and requires both basal-plane and $c$-axis field components. For example, an applied field with components $E_x$ and $E_z$ generates a transverse current $j_y^{(2)}\propto (D_{xx}-D_{zz})E_xE_z$. Therefore, no BCD-induced nonlinear Hall current is expected for an electric field confined to the basal plane. Furthermore, the full BCD tensor is traceless, as follows from the vanishing occupation-weighted integral of the Berry-curvature divergence after summing over all bands~\cite{Tsirkin2018}. Together with the $622$ symmetry constraints, this implies $D_{zz}=-2D_{xx}$, leaving only one independent BCD component.


Figures~\ref{Figure3}(c,d) show the calculated diagonal BCD components of the two HfSn$_2$ enantiomers as functions of chemical potential. The BCD is finite at the Fermi level and exhibits pronounced chemical-potential dependence. Unlike the SHC, its nonzero components reverse sign between enantiomers, while their magnitudes are preserved at each chemical potential. The BCD combines a polar momentum-derivative index and an axial Berry-curvature index, and therefore transforms as a rank-two pseudotensor~\cite{Sodemann2015}. Under the mirror mapping relating the two structures, the BCD transforms as

\begin{equation}
    D^{181}=\det(M_{xy})M_{xy}D^{180}M_{xy}^{T}=-D^{180}.
\end{equation}

Since $M_{xy}$ is diagonal, different tensor components do not mix. Each diagonal component transforms as $D^{181}_{aa}=\det(M_{xy})(M_{xy})_{aa}^{2}D^{180}_{aa}=-D^{180}_{aa}$ for $a=x,y,z$, with no summation over $a$, consistent with the sign reversal previously reported~\cite{BCD_joseph2024chirality}. The band-resolved Berry curvature along the selected off-plane path is provided in the Supplemental Material~\ref{supp_bc_band}, highlighting regions with large $\Omega_z$ near the Fermi level. Consequently, for a fixed electric-field configuration with both in-plane and out-of-plane components, the BCD-induced nonlinear Hall current reverses sign between the two enantiomers, in contrast to the invariant intrinsic spin Hall conductivity.

A finite BCD has previously been predicted for the C40 compound NbSi$_2$, exhibiting strong chemical-potential dependence and opposite signs for the two structural enantiomers~\cite{BCD_joseph2024chirality}. Comparison with TaSi$_2$ and MoSi$_2$ (Supplemental Fig.~\ref{supp2}) reveals distinct magnitudes and energy dependences across the C40 family.~Among the three compounds investigated here, TaSi$_2$ exhibits the largest BCD near its Fermi level, whereas MoSi$_2$ shows a comparatively weak response. HfSn$_2$ and TaSi$_2$ exhibit appreciable BCD features over a broader chemical-potential range.

\vspace{-10pt}
\section{Conclusions}
\vspace{-10pt}

The chemical diversity of the C40 family places related electronic features at different energies relative to the Fermi level, providing a framework for examining the influence of composition and electronic filling on their properties.~In HfSn$_2$, the quasi-two-dimensional $\gamma$ Fermi-surface sheet exhibits a predominantly radial in-plane spin texture. Among the three-dimensional pockets, those centered at H exhibit predominantly radial spin textures, whereas those centered at M show stronger deviations from radial alignment. Comparing the two enantiomers reveals a reversal of the spin polarization at the same momentum, while the Fermi-surface geometry and characteristic spin-texture patterns are preserved. Related symmetry-constrained spin-texture features are expected across the C40 family, although their detailed form depends on the local band symmetry and orbital character.

Regarding transport properties, HfSn$_2$ exhibits the largest Fermi-level SHC among the three C40 compounds considered here, with $\sigma^{z}_{xy}=485~(\hbar/e)(\Omega\,\mathrm{cm})^{-1}$, increasing to approximately $750~(\hbar/e)(\Omega\,\mathrm{cm})^{-1}$ near $E-E_F=0.3$~eV. The BCD is also finite at the Fermi level and strongly energy dependent, with TaSi$_2$ exhibiting the largest near-Fermi-level BCD among the compounds studied. Reversing structural handedness preserves the SHC but reverses the BCD, establishing distinct handedness dependences for spin and nonlinear charge transport in HfSn$_2$. Importantly, the BCD-induced nonlinear Hall response requires both in-plane and out-of-plane electric-field components, and its sign reverses between enantiomers. These symmetry-governed relations are also expected for other nonmagnetic C40 compounds.

Previous studies of C40 compounds have revealed diverse chirality-related electronic, transport, and lattice-dynamical phenomena~\cite{Shiota2021,ishida2023enhanced,BCD_joseph2024chirality,phonon_weyl}. HfSn$_2$ broadens this landscape beyond the extensively studied transition-metal disilicides by combining a handedness-dependent Fermi-surface spin texture with intrinsic SHC and BCD responses.~The variation across the compounds considered here and with chemical potential suggests routes to enhance these responses through carrier-density tuning or chemical substitution within the C40 framework. Carrier tuning could access favorable electronic states, while substitution can additionally modify orbital hybridization and SOC, reshaping the Berry and spin Berry-curvature distributions. These findings motivate further exploration of the chemical flexibility of the C40 family to combine favorable SOC-induced electronic features with suitable filling, while structural handedness provides complementary control over the sign of the BCD.

\vspace{-10pt}
\section{Computational Methods} \label{sec:compu}

\subsubsection{First-principles and Wannier calculations}

Density functional theory (DFT) calculations were performed using the Vienna \textit{ab initio} Simulation Package (VASP)~\cite{vasp_kresse1996efficiency,vasp1_kresse1996efficient}. The interaction between ion cores and valence electrons was described within the projector augmented-wave (PAW) formalism, while exchange-correlation effects were treated using the generalized gradient approximation (GGA) in the Perdew-Burke-Ernzerhof (PBE) parameterization~\cite{vasp2_perdew1996generalized,vasp3_blochl1994projector}. Structural relaxations and electronic-structure calculations were performed including spin-orbit coupling (SOC). Reciprocal-space integrations employed a $\Gamma$-centered Monkhorst-Pack $9\times9\times5$ $k$-point mesh together with a plane-wave cutoff energy of 500~eV. The electronic self-consistency criterion was set to $10^{-6}$~eV per unit cell, and the atomic positions were relaxed until the residual forces on every atom were below $10^{-2}$~eV/\AA.

The Wannier basis was constructed from the transition-metal $d$ orbitals (Hf $5d$, Ta $5d$, and Mo $4d$) together with the $p$ orbitals of Sn ($5p$) and Si ($3p$), using maximally localized Wannier functions as implemented in Wannier90~\cite{wannier90_mostofi2008wannier90}. The resulting Wannier Hamiltonians were subsequently used to evaluate the Berry-curvature-related transport properties. Berry curvature, spin Berry curvature, intrinsic spin Hall conductivity, and Berry curvature dipole were calculated using WannierBerri ~\cite{WB_tsirkin2021high} on dense Wannier-interpolated $k$-point meshes.


\subsubsection{Spin Hall conductivity}
The intrinsic spin Hall conductivity (SHC) was calculated within the Kubo linear-response formalism using the Wannier-interpolation scheme of Ryoo \emph{et al.}~\cite{WB_ryoo2019computation}, as implemented in WannierBerri~\cite{WB_tsirkin2021high}. The SHC tensor is given by

\begin{equation}
    \sigma_{\alpha\beta}^{\gamma} = e\hbar \sum_n \int_{\mathrm{BZ}}
    \frac{d^3k}{(2\pi)^3}\, f_{n\mathbf{k}}\,
    \Omega_{n,\alpha\beta}^{\gamma}(\mathbf{k}),
    \label{eq:shc}
\end{equation}

where $\alpha$ denotes the spin-current flow direction, $\beta$ the direction of the applied electric field, and $\gamma$ the spin-polarization direction. The spin Berry curvature is

\begin{equation}
    \Omega_{n,\alpha\beta}^{\gamma}(\mathbf{k}) = -2\,\mathrm{Im}
    \sum_{m\neq n} \frac{\langle u_{n\mathbf{k}}|\hat{J}_{\alpha}^{\gamma}
    |u_{m\mathbf{k}}\rangle\langle u_{m\mathbf{k}}|\hat{v}_{\beta}
    |u_{n\mathbf{k}}\rangle}{(\varepsilon_{n\mathbf{k}}-\varepsilon_{m\mathbf{k}})^2},
\end{equation}

where $\hat{v}_{\beta}$ is the velocity operator and $\hat{J}_{\alpha}^{\gamma} = \tfrac{1}{2}\{\hat{s}^{\gamma},\hat{v}_{\alpha}\}$ is the symmetrized spin-current operator. Brillouin-zone integrations were performed on a dense uniform $418\times418\times260$ Wannier-interpolated $k$-point mesh to ensure convergence of the intrinsic SHC.

\subsubsection{Berry curvature dipole}
The Berry curvature dipole (BCD) was calculated using the Fermi-sea formalism~\cite{WB_FERMISEA_liu2023covariant} as implemented in WannierBerri~\cite{WB_tsirkin2021high}. The BCD tensor is given by

\begin{equation}
    D_{ab} = \sum_n \int_{\mathrm{BZ}} \frac{d^3k}{(2\pi)^3}\,
    f_0(\varepsilon_{n\mathbf{k}})\,
    \frac{\partial \Omega_n^{b}(\mathbf{k})}{\partial k_a},
\end{equation}

where $a,b \in \{x,y,z\}$, $f_0(\varepsilon_{n\mathbf{k}})$ is the Fermi-Dirac distribution function, and $\Omega_n^{b}(\mathbf{k})$ is the $b$-th Cartesian component of the Berry curvature of band $n$. Brillouin-zone integrations were performed on a dense uniform $418\times418\times260$ Wannier-interpolated $k$-point mesh at 100~K.

\vspace{-10pt}
\section{Data availability}
\vspace{-10pt}

The data supporting the findings of this study are openly available on Zenodo~\cite{hfsn2_dataset}. The archive includes crystal structures, first-principles and Wannier calculation inputs, band-structure data, processed WannierBerri outputs, plotting scripts, and interactive spin-texture visualizations. Large intermediate Wannier files are omitted because of their size and can be regenerated using the supplied inputs and the computational methods described in this work.


\vspace{-10pt}
\section{Acknowledgments}
\vspace{-10pt}

M.G.V. thanks support to Canada Excellence Research Chairs Program for Topological Quantum Matter, Diputaci\'on Foral de Gipuzkoa Programa Mujeres y Ciencia, PID2025-172166NB-C22 and the Europa Excelencia program (Project EUR2026-179096) funded
by MICIU/AEI/10.13039/501100011033. This work has been funded by the Deutsche Forschungsgemeinschaft (DFG, German Research Foundation), through the Würzburg-Dresden Cluster of Excellence on Complexity.~This work has received support from the French government, managed by the National Research Agency (ANR), under the France 2030 program as part CaeSAR project, reference "ANR-23-EXES  0001” and the Normandy Region.


\bibliographystyle{achemso} 
\bibliography{reference}

\clearpage

\begin{bibunit}[achemso]
\makeatletter
\def\@extra@b@citeb{supp}
\def\@extra@binfo{supp}
\makeatother
\renewcommand{\theHfigure}{supp.\arabic{figure}}
\renewcommand{\theHtable}{supp.\arabic{table}}
\newpage
\onecolumngrid
\pagenumbering{arabic}
\renewcommand{\thepage}{S\arabic{page}}

\section*{\Large Crystal Handedness Controls Spin Textures and \\Nonlinear Hall Responses in C40 HfSn$_2$}
\vspace{20pt}
\begin{center}
    {\Large Supporting Information}
\end{center}
\vspace{20pt}
\begin{center}

Jorge Cardenas-Gamboa,$^{1,*}$
I\~nigo Robredo-Magro,$^{2}$
Jonathan Alaria,$^{3,4,5}$
Matthew J. Rosseinsky,$^{6}$
Claudia Felser,$^{7}$
Jeroen van den Brink,$^{1,8}$
and Maia G. Vergniory$^{9,10,11,\dagger}$\\

\vspace{10pt}

\textit{$^{1}$Leibniz Institute for Solid State and Materials Research Dresden, 01069 Dresden, Germany}\\
\vspace{5pt}

\textit{$^{2}$Luxembourg Institute of Science and Technology (LIST), L-4362 Esch/Alzette, Luxembourg}\\
\vspace{5pt}

\textit{$^{3}$Department of Physics, University of Liverpool, Oxford Street, Liverpool L69 7ZE, United Kingdom}\\
\vspace{5pt}

\textit{$^{4}$Laboratoire CRISMAT, Universit\'e de Caen Normandie, ENSICAEN, CNRS UMR 6508, Normandie Univ., Caen, France}\\
\vspace{5pt}

\textit{$^{5}$School of Physics, University College Cork, Cork T12 YN60, Ireland}\\
\vspace{5pt}

\textit{$^{6}$Materials Innovation Factory, Department of Chemistry, University of Liverpool, Liverpool, United Kingdom}\\
\vspace{5pt}

\textit{$^{7}$Max Planck Institute for Chemical Physics of Solids, 01187 Dresden, Germany}\\
\vspace{5pt}

\textit{$^{8}$W\"urzburg-Dresden Cluster of Excellence ctd.qmat, Technische Universit\"at Dresden, 01062 Dresden, Germany}\\
\vspace{5pt}

\textit{$^{9}$Donostia International Physics Center, 20018 Donostia-San Sebasti\'an, Spain}\\
\vspace{5pt}

\textit{$^{10}$D\'epartement de Physique et Institut Quantique, Universit\'e de Sherbrooke, Sherbrooke, QC J1K 2R1, Canada}\\
\vspace{5pt}

\textit{$^{11}$Regroupement Qu\'eb\'ecois sur les Mat\'eriaux de Pointe (RQMP), Montr\'eal, QC H3T 3J7, Canada}\\
\vspace{5pt}

\textit{$^{*}$jicg1@ifw-dresden.de,
$^{\dagger}$maia.vergniory@usherbrooke.ca} \\

\end{center}

\renewcommand{\thetable}{S\arabic{table}}
\renewcommand{\thefigure}{S\arabic{figure}}
\setcounter{figure}{0}
\setcounter{table}{0}

\clearpage
\section{Optimized parameters for C40 structures} \label{sec:optimized}

\begin{table*}[htbp]
\centering
\caption{Optimized structural parameters and Wyckoff positions of the C40 compounds considered in this work. All structures belong to the hexagonal C40 structure, with $a=b$, $\alpha=\beta=90^\circ$, and $\gamma=120^\circ$.\\}
\label{tab:c40_structures}
\begin{tabular}{cccccccccc}
\hline\hline
$N_{\mathrm{VEC}}$ & Compound & Space group & $a$ (\AA) & $c$ (\AA) & Atom & Wyckoff & $x$ & $y$ & $z$ \\
\hline \\
\multirow{2}{*}{12} & \multirow{2}{*}{TiSi$_{2}$} & \multirow{2}{*}{P6$_{2}$22 (180)} & \multirow{2}{*}{4.726839} & \multirow{2}{*}{6.588218} & Ti & 3d & 0.500000 & 0.500000 & 0.833333 \\
 &  &  &  &  & Si & 6j & 0.162197 & 0.837803 & 0.833333 \\ \\
\multirow{2}{*}{12} & \multirow{2}{*}{ZrSn$_{2}$} & \multirow{2}{*}{P6$_{2}$22 (180)} & \multirow{2}{*}{5.572904} & \multirow{2}{*}{7.732818} & Zr & 3c & 0.000000 & 0.500000 & 0.000000 \\
 &  &  &  &  & Sn & 6i & 0.664375 & 0.832187 & 0.000000 \\ \\
\multirow{2}{*}{12} & \multirow{2}{*}{HfSn$_{2}$} & \multirow{2}{*}{P6$_{2}$22 (180)} & \multirow{2}{*}{5.532055} & \multirow{2}{*}{7.680784} & Hf & 3c & 0.500000 & 0.500000 & 0.333333 \\
 &  &  &  &  & Sn & 6i & 0.335374 & 0.167687 & 0.666667 \\ \\
\hline \\ 
\multirow{2}{*}{13} & \multirow{2}{*}{TaGe$_{2}$} & \multirow{2}{*}{P6$_{2}$22 (180)} & \multirow{2}{*}{5.005170} & \multirow{2}{*}{6.811682} & Ge & 6j & 0.164571 & 0.835429 & 0.833333 \\
 &  &  &  &  & Ta & 3d & 0.500000 & 0.500000 & 0.833333 \\ \\
\multirow{2}{*}{13} & \multirow{2}{*}{TaSi$_{2}$} & \multirow{2}{*}{P6$_{2}$22 (180)} & \multirow{2}{*}{4.800249} & \multirow{2}{*}{6.605524} & Ta & 3d & 0.500000 & 0.500000 & 0.833333 \\
 &  &  &  &  & Si & 6j & 0.159236 & 0.840764 & 0.833333 \\ \\
\multirow{2}{*}{13} & \multirow{2}{*}{VSi$_{2}$} & \multirow{2}{*}{P6$_{2}$22 (180)} & \multirow{2}{*}{4.560022} & \multirow{2}{*}{6.368786} & V & 3d & 0.500000 & 0.500000 & 0.833333 \\
 &  &  &  &  & Si & 6j & 0.163022 & 0.836978 & 0.833333 \\ \\
\hline \\
\multirow{2}{*}{14} & \multirow{2}{*}{CrSi$_{2}$} & \multirow{2}{*}{P6$_{2}$22 (180)} & \multirow{2}{*}{4.405207} & \multirow{2}{*}{6.363186} & Cr & 3d & 0.500000 & 0.500000 & 0.833333 \\
 &  &  &  &  & Si & 6j & 0.166232 & 0.833768 & 0.833333 \\ \\ 
\multirow{2}{*}{14} & \multirow{2}{*}{MoSi$_{2}$} & \multirow{2}{*}{P6$_{2}$22 (180)} & \multirow{2}{*}{4.608604} & \multirow{2}{*}{6.610143} & Mo & 3c & 0.500000 & 0.500000 & 0.333333 \\
 &  &  &  &  & Si & 6i & 0.163994 & 0.836006 & 0.333333 \\ \\
\multirow{2}{*}{14} & \multirow{2}{*}{WSi$_{2}$} & \multirow{2}{*}{P6$_{2}$22 (180)} & \multirow{2}{*}{4.615523} & \multirow{2}{*}{6.644584} & W & 3d & 0.500000 & 0.000000 & 0.500000 \\
 &  &  &  &  & Si & 6j & 0.836343 & 0.672686 & 0.500000 \\ \\
\hline\hline
\end{tabular}
\label{table:parametersc40}
\end{table*}

\clearpage

\section{Electronic structure of HfSn$_2$}

HfSn$_2$ crystallizes in the chiral hexagonal C40 structure with space group $P6_222$ (No.~180), as introduced in the main text. The electronic density of states (DOS) of HfSn$_2$ is shown in Supplementary Fig.~\ref{supp:dos-bands-fs}(b-d). The total DOS (Fig.~\ref{supp:dos-bands-fs}(b)) reveals the metallic character of the compound, with a finite density of states at the Fermi level. The low-energy electronic structure is dominated by hybridized Hf and Sn states, with the Hf contribution arising primarily from the $5d$ orbitals and the Sn contribution from the $5p$ orbitals (Figs.~\ref{supp:dos-bands-fs}(c) and \ref{supp:dos-bands-fs}(d)). In contrast, the Sn $5s$ states are located several eV below the Fermi level and therefore do not contribute to the states around $E_F$. The calculated bulk band structure and corresponding Fermi surface are shown in Supplementary Fig.~\ref{supp:dos-bands-fs}(e,f). Including spin-orbit coupling lifts the spin degeneracy of the electronic bands away from the time-reversal invariant momenta, while Kramers degeneracy is preserved at these points~\cite{intr_chang2018topological}. Four groups of bands, labeled $\alpha$, $\beta$, $\gamma$, and $\delta$ in Fig.~\ref{supp:dos-bands-fs}(f), cross the Fermi level and give rise to a multiband Fermi surface. The $\alpha$ sheets form closed hole pockets centered around M and H, while the $\beta$ sheets form complex three-dimensional pockets. The $\delta$ sheet corresponds to a small closed pocket, whereas the $\gamma$ sheet forms a quasi-two-dimensional cylinder extending along the $k_z$ direction.

\begin{figure*}[h]
    \centering
    \includegraphics[width=\linewidth]{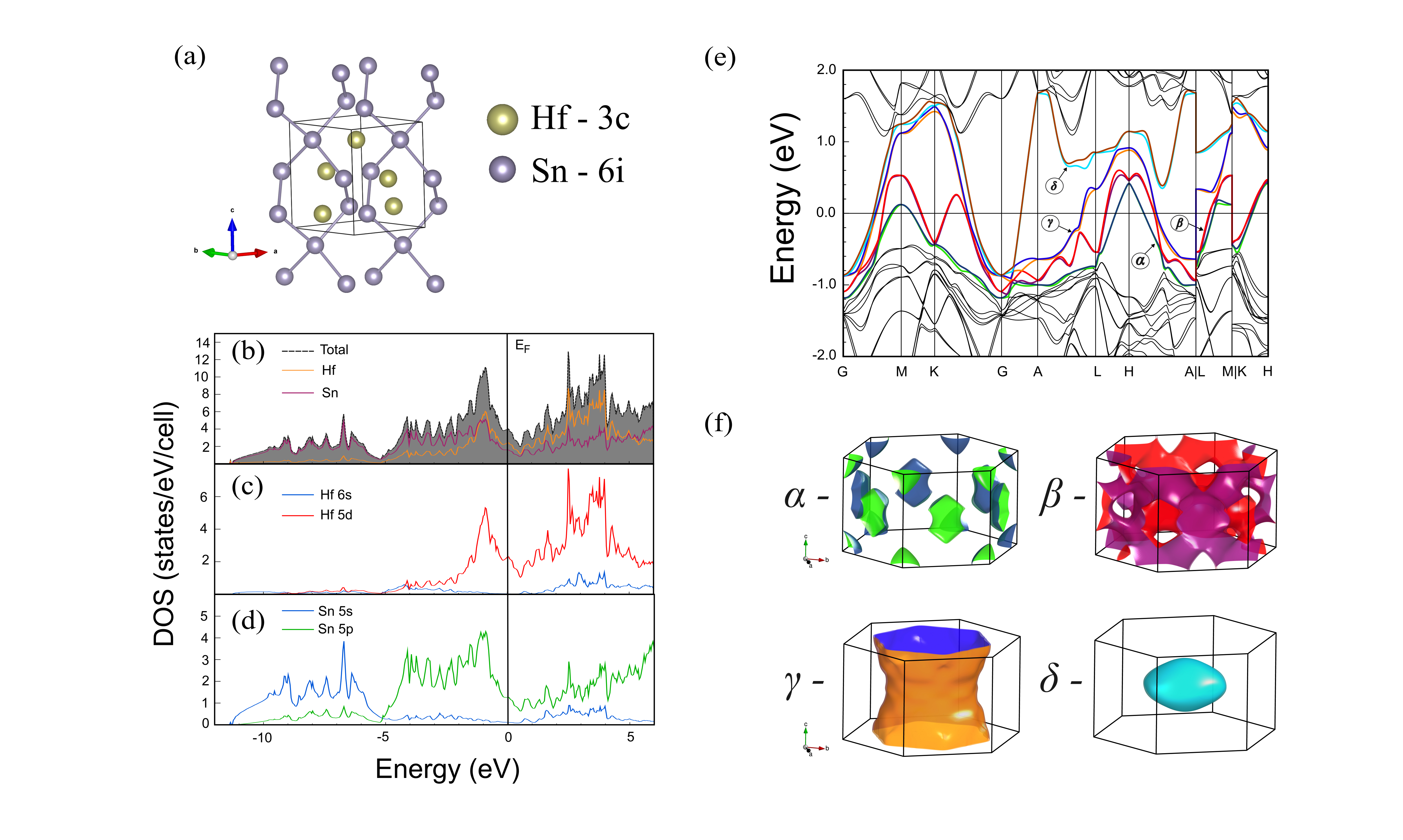}
    \caption{\textbf{Structural and electronic properties of HfSn$_2$.} (a) Crystal structure of HfSn$_2$ in the hexagonal C40 phase (space group $P6_222$). Hf atoms (yellow) are embedded within a three-dimensional framework formed by Sn atoms (purple). (b) Total and atom-projected electronic density of states (DOS). (c) Orbital-resolved DOS of the Hf $6s$ and $5d$ states. (d) Orbital-resolved DOS of the Sn $5s$ and $5p$ states. The vertical dashed line indicates the Fermi energy, $E_F$. (e) Bulk electronic band structure along the high-symmetry directions of the hexagonal Brillouin zone. (f) Corresponding Fermi surface at $E_F$, showing the $\alpha$, $\beta$, $\gamma$, and $\delta$ sheets discussed in the text.}
    \label{supp:dos-bands-fs}
\end{figure*}

\clearpage

\section{Two-dimensional spin-texture cuts of the $\gamma$ Fermi surface}

\begin{figure}[h]
    \centering
    \includegraphics[width=\linewidth]{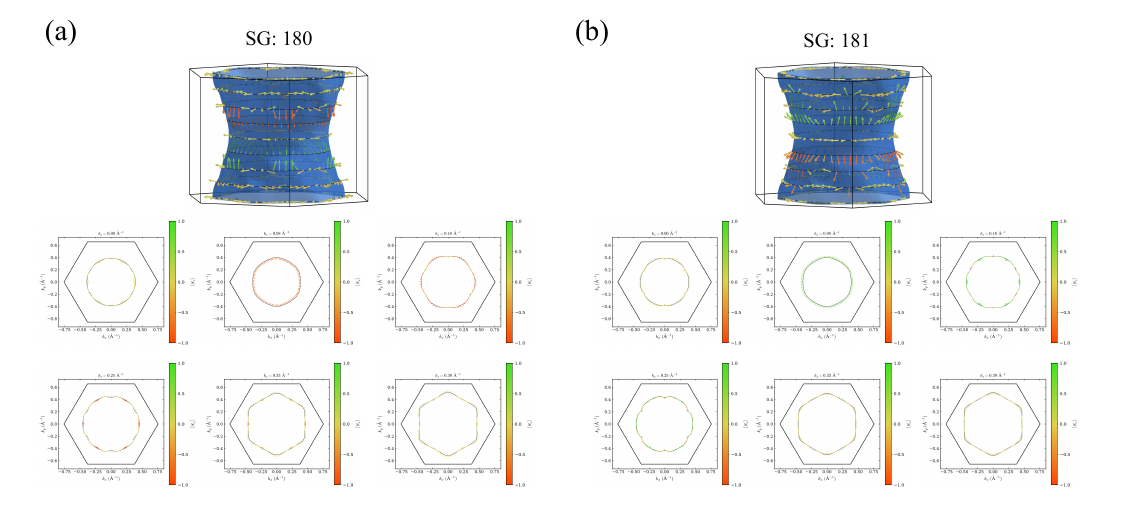}
    \caption{\textbf{Enantiomer-dependent two-dimensional spin texture of the $\gamma$ Fermi surface.}
    Constant-$k_z$ cuts of the quasi-two-dimensional $\gamma$ sheet between $k_z=0$ and $0.4$~\AA$^{-1}$ for (a) $P6_2 22$ (SG~180) and (b) $P6_4 22$ (SG~181).
    Arrows indicate the in-plane spin components, while their color represents $\langle s_z\rangle$.}
    \label{supp_spin_texture}
\end{figure}

To further resolve the three-dimensional spin texture of the quasi-two-dimensional $\gamma$ Fermi surface, Fig.~\ref{supp_spin_texture} shows constant-$k_z$ cuts between $k_z=0$ and $0.4$~\AA$^{-1}$ for both enantiomers, extending from the $\Gamma$ plane toward the A plane. The in-plane spin projection is predominantly radial around the $\Gamma$-A axis and exhibits the sixfold rotational symmetry of the crystal. This pattern is consistent with the Weyl-like spin-momentum locking allowed by nonpolar chiral little groups~\cite{MeraAcosta2021,Roy2022,GosalbezMartinez2023}. Comparing the two enantiomers at the same momentum reveals opposite in-plane spin orientations and opposite out-of-plane components. Within each enantiomer, $\langle s_z\rangle$ vanishes at $k_z=0$ and becomes finite at intermediate $k_z$, before being suppressed on approaching $k_z=\pi/c$.

\clearpage
\section{Spin Hall Conductivity and Berry Curvature Dipole of TaSi$_2$ and MoSi$_2$} 

\begin{figure}[h]
    \centering
    \includegraphics[width=\linewidth]{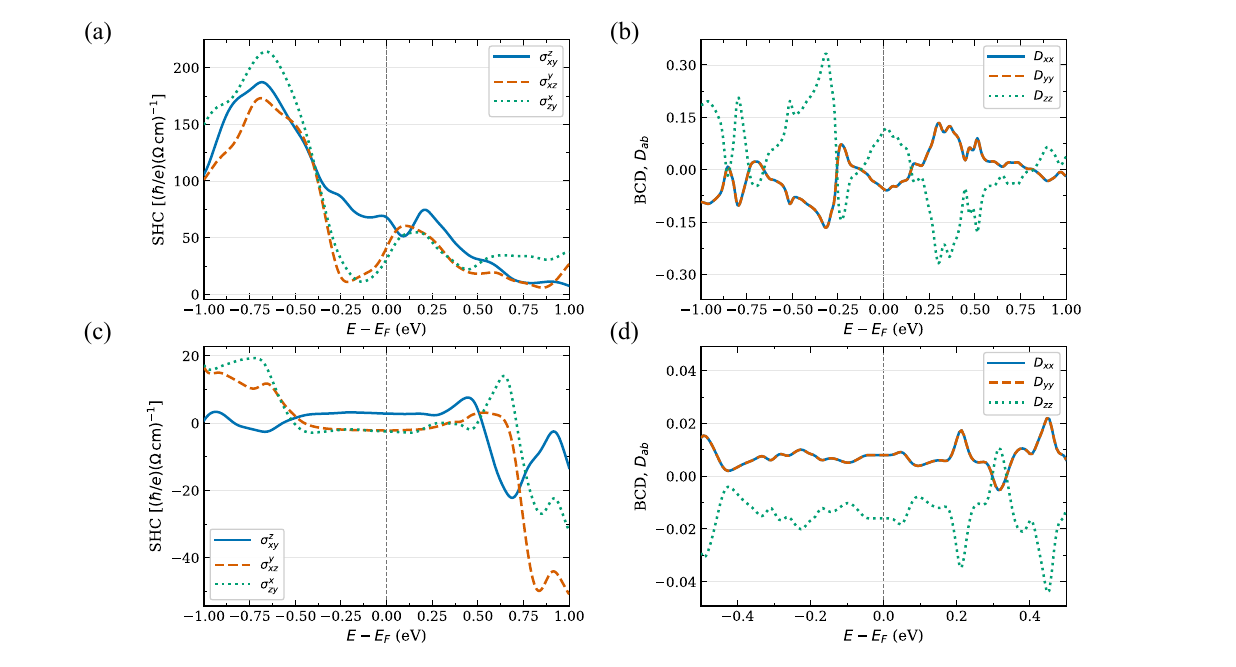}
    \caption{\textbf{Spin Hall conductivity and Berry curvature dipole of representative C40 compounds.} Chemical-potential dependence of the intrinsic spin Hall conductivity and Berry curvature dipole for TaSi$_2$ ($N_{\mathrm{VEC}}=13$) and MoSi$_2$ ($N_{\mathrm{VEC}}=14$). Panels (a) and (b) show the three independent SHC components and the diagonal BCD components of TaSi$_2$, respectively. Panels (c) and (d) show the corresponding SHC and BCD components of MoSi$_2$, respectively.}
    \label{supp2}
\end{figure}

To complement the HfSn$_2$ transport results discussed in the main text, we calculated the intrinsic spin Hall conductivity (SHC) and Berry curvature dipole (BCD) of TaSi$_2$ and MoSi$_2$, representative C40 compounds with  $N_{\mathrm{VEC}}=13$ and 14, respectively. Both compounds share the  crystallographic point group $622$ with HfSn$_2$ and therefore obey the same symmetry constraints on their SHC and BCD tensors. Figure~\ref{supp2} shows the chemical-potential dependence of the three independent SHC components and the diagonal BCD components for TaSi$_2$ and MoSi$_2$.

\clearpage
\section{Spin Berry Curvature Along $k-$ Path}

\begin{figure}[h]
    \centering
    \includegraphics[width=\linewidth]{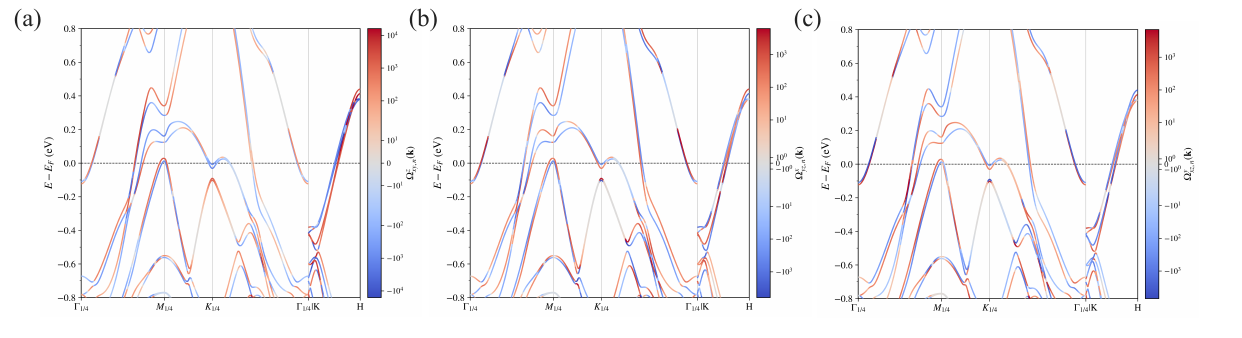}
    \caption{Band-resolved spin Berry curvature along the off-plane k-path for the $\Omega^{z}_{xy}$ (a), $\Omega^{x}_{yz}$ (b), and $\Omega^{y}_{zx}$ (c) components. The first part of the path lies at fixed $k_z=1/4$, while K-H probes the out-of-plane direction. The color scale indicates the magnitude and sign of the spin Berry curvature.}
    \label{supp_shc_band}
\end{figure}

To further analyze the momentum-space distribution of the spin Berry curvature, Fig.~\ref{supp_shc_band} shows the band-resolved spin Berry curvature along a path chosen to emphasize the dominant $z$-polarized contribution. In contrast to the conventional high-symmetry paths confined to the $k_z=0$ and $k_z=1/2$ planes, we consider the off-plane path $\Gamma_{1/4}$-M$_{1/4}$-K$_{1/4}$-$\Gamma_{1/4}$ $|$ K-H, where $\Gamma_{1/4}=(0,0,1/4)$, M$_{1/4}=(1/2,0,1/4)$, and K$_{1/4}=(1/3,1/3,1/4)$ are defined at fixed $k_z=1/4$ in reduced reciprocal coordinates. The additional K-H segment probes the evolution along the out-of-plane direction. This path therefore provides a clearer visualization of the $\Omega^{z}_{xy}$ contribution, which dominates the calculated spin Hall response, while retaining the other symmetry-allowed spin Berry curvature components for comparison. 

\section{Berry Curvature Along $k-$ Path}

\begin{figure}[h]
    \centering
    \includegraphics[width=\linewidth]{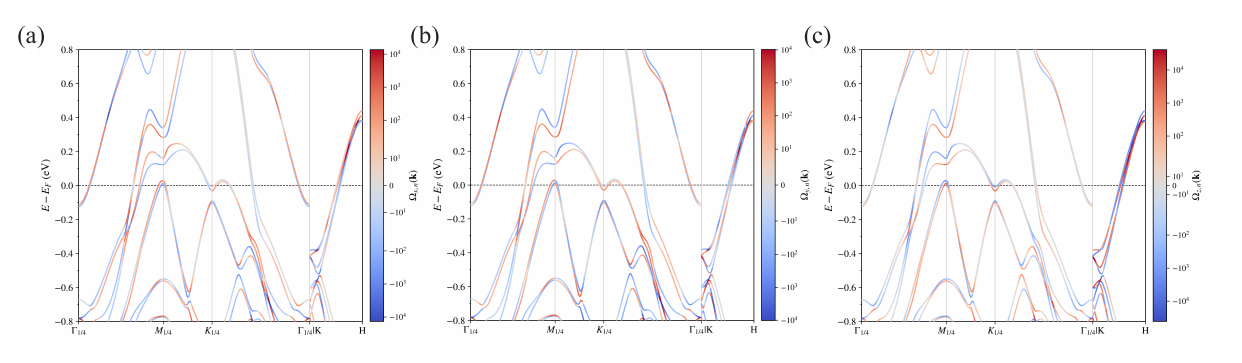}
    \caption{Band-resolved Berry curvature contribution along the off-plane k-path for the $\Omega_x$ (a), $\Omega_y$ (b), and $\Omega_z$ (c) components. The color scale indicates the magnitude and sign of the Berry curvature.}
    \label{supp_bc_band}
\end{figure}

Figure~\ref{supp_bc_band} shows the band-resolved Berry curvature along the same k-path explained above. In particular, this representation highlights the regions of enhanced $\Omega_z$ associated with spin-orbit-split bands and nearby band crossings, providing a direct momentum-resolved view of the Berry-curvature features relevant to the transverse response.

\gdef\thepage{S\arabic{page}}
\clearpage
\makeatletter
\let\thebibliography\NAT@thebibliography
\let\endthebibliography\endNAT@thebibliography
\let\NAT@bibsetnum\NATx@bibsetnum
\makeatother
\renewcommand{\bibsection}{\section*{Supplementary References}}
\putbib[reference]
\clearpage
\end{bibunit}

\end{document}